\documentclass[reprint,amsmath,amssymb,aip,floatfix,nobibnotes]{revtex4-2}
\setcitestyle{square,numbers,comma}
\usepackage{booktabs}   %
\usepackage{multirow}   %
\usepackage[utf8]{inputenc}
\usepackage[T1]{fontenc}
\usepackage{mathptmx}
\usepackage[version=4]{mhchem}
\usepackage{etoolbox}
\usepackage{graphicx}
\usepackage{dcolumn}
\usepackage{bm}
\usepackage{siunitx}
\usepackage{blkarray}
\usepackage{braket}
\usepackage[hidelinks]{hyperref}
\DeclareSIUnit\angstrom{\text {Å}}
\DeclareSIUnit\atomicmassunit{u}
\DeclareSIUnit\elementarycharge{\text {\ensuremath {e}}}
\DeclareSIUnit\bohr{\text {\ensuremath {a}}_{0}}
\usepackage{comment}

\makeatletter
\def\@email#1#2{%
 \endgroup
 \patchcmd{\titleblock@produce}
  {\frontmatter@RRAPformat}
  {\frontmatter@RRAPformat{\produce@RRAP{*#1\href{mailto:#2}{#2}}}\frontmatter@RRAPformat}
  {}{}
}%
\makeatother
\begin{document}
\title[Explicit Long-Range Electrostatics in GRACE via Learned Born Effective Charges]{Explicit Long-Range Electrostatics in GRACE via Learned Born Effective Charges}
\author{Angela Rittsteuer\textsuperscript{*}}
\email{angela.rittsteuer@univie.ac.at}
\affiliation{%
University of Vienna, Faculty of Physics, Computational Materials Science, Kolingasse 14-16, A-1090 Vienna, Austria
}
\affiliation{%
University of Vienna, Vienna Doctoral School in Physics, Boltzmanngasse 5, A-1090 Vienna, Austria
}
\author{Anton Bochkarev}
\affiliation{%
Interdisciplinary Centre for Advanced Materials Simulation (ICAMS), Ruhr-University Bochum, 44780 Bochum, Germany
}
\author{Tobias Hilpert}
\affiliation{%
University of Vienna, Faculty of Physics, Computational Materials Science, Kolingasse 14-16, A-1090 Vienna, Austria
}
\affiliation{%
University of Vienna, Vienna Doctoral School in Physics, Boltzmanngasse 5, A-1090 Vienna, Austria
}
\author{Bernhard Schmiedmayer}
\affiliation{%
University of Vienna, Faculty of Physics, Computational Materials Science, Kolingasse 14-16, A-1090 Vienna, Austria
}
\affiliation{VASP Software GmbH, Berggasse 21/14, A-1090 Vienna, Austria}
\author{Ralf Drautz}
\affiliation{%
Interdisciplinary Centre for Advanced Materials Simulation (ICAMS), Ruhr-University Bochum, 44780 Bochum, Germany
}
\author{Georg Kresse}
\affiliation{%
University of Vienna, Faculty of Physics, Computational Materials Science, Kolingasse 14-16, A-1090 Vienna, Austria
}
\affiliation{VASP Software GmbH, Berggasse 21/14, A-1090 Vienna, Austria}
\date{\today}
\begin{abstract}
Accurately capturing long-range electrostatic interactions remains a
persistent challenge for machine-learned interatomic potentials (MLIPs). We address
this by augmenting the Graph Atomic Cluster Expansion (GRACE) architecture with an explicit long-range
electrostatic contribution motivated by the connection between
Born effective charges, dielectric screening, and the dipolar response of
polar materials. The model represents the polarization through learned
atom-centered contributions, from which Born effective charges are obtained
by automatic differentiation and used as explicit training targets. The same learned
quantities enter a reciprocal-space Ewald expression for the long-range
energy.
We evaluate the approach for solid and liquid \ce{NaCl}, \ce{ZrO2}, \ce{H2O},
and the halide perovskite \ce{MAPbI3}. The explicit long-range model shows
improved transferability to supercells substantially larger than those used
for training, while short-range models exhibit a stronger degradation in
accuracy. Including \emph{ab initio} Born effective charges in the training data yields substantially more accurate Born effective charges than training the same long-range model on energies and forces alone. Finally, phonon calculations show that the increased
effective range of a 2-layer GRACE model is insufficient to reproduce 
the nonanalytic longitudinal-optical and transverse-optical (LO–TO) splitting
characteristic of polar materials near the Brillouin-zone center, whereas the
explicit long-range model recovers this behavior. Phonons in polar materials, therefore, form an excellent test for long-range force fields.
\end{abstract}
\maketitle
\section{Introduction}
\label{sec:intro}

Electrostatic interactions are intrinsically long-ranged and play a fundamental role in determining the structural, dynamical, and response properties of materials. Their accurate description remains a major challenge for MLIPs that are most commonly formulated in terms of local atomic environments within a finite cutoff radius~\cite{Behler_parinello,bartok2010gaussian,bartok2013representing,drautz2019atomic}. While such locality is well-suited for describing short-range chemical
interactions, it is fundamentally at odds with the asymptotic nature of
Coulomb interactions~\cite{anstine2023machine}. As machine-learning potentials are increasingly applied to systems containing thousands or millions of atoms~\cite{nguyencong2021billion,guo2022extending,Musaelian2023}, the limitations of a purely local description become particularly apparent~\cite{grisafi_lode_2019,Zhang2022DPLR}. In a finite-cutoff model, interactions between distant regions of a system can influence one another only indirectly through the learned local representation. The model does not explicitly enforce the correct long-range decay of electrostatic interactions, and errors associated with this approximation can become increasingly important as the system size changes. Developing MLIPs that retain the computational efficiency of local models while accurately representing long-range electrostatics is therefore essential for extending their predictive capability to a broader range of materials and physical phenomena.

Message-passing neural networks (MPNNs), including NequIP~\cite{batzner20223} and MACE~\cite{batatia2022mace}, have substantially advanced the accuracy and transferability of MLIPs~\cite{Leimeroth2025}. These architectures iteratively propagate information between neighboring atoms, allowing increasingly complex correlations to be encoded as the number of message-passing layers is increased. The resulting effective receptive field can therefore extend to multiple cutoffs of the individual interactions. Nevertheless, this increased receptive field should not be confused with an explicit treatment of long-range physics. Standard MPNNs remain semilocal in their construction. Information is exchanged through a finite sequence of message-passing operations on a neighborhood graph, and the model contains no explicit term that imposes the functional form or asymptotic behavior of Coulomb interactions. Long-range correlations may consequently be learned implicitly through network depth and the distribution of training configurations, but their representation is not constrained by the underlying physics of electrostatics. This distinction becomes particularly important when a model is required to extrapolate across length scales or reproduce collective phenomena whose characteristic behavior extends well beyond the atomic environment captured by message passing.

Several strategies have therefore been developed to incorporate nonlocal effects explicitly into MLIPs. One class of approaches modifies the representation itself to include information extending beyond the local neighborhood. Long-Distance Equivariant (LODE) representations and related descriptors construct atom-centered features that incorporate information from the entire system and are consequently nonlocal by construction~\cite{grisafi_lode_2019,Faller2024}. Ewald message passing takes a different approach by incorporating reciprocal-space Ewald summation directly into the message-passing operation, allowing long-range information to enter the learned atomic representations at each layer~\cite{Kosmala2023}. These approaches provide mechanisms through which distant atoms can influence the learned representation without relying solely on increasing the depth of a local MLIP.

A second class of approaches separates the long-range contribution from the short-range contribution by introducing a learned, atom-resolved quantity that enters an explicit electrostatic energy expression. A prominent example is the prediction of environment-dependent atomic charges, an idea that dates back to third-generation Behler--Parrinello neural-network potentials~\cite{Behler_2011}. Fourth-generation approaches subsequently introduced global charge equilibration, allowing the atomic charges to respond self-consistently to the environment and enabling charge transfer~\cite{Behler_2021_4th_gen_nn,Goedecker_2025_charge_densities}. Other approaches predict atomic charges directly as auxiliary quantities of the neural network~\cite{Unke2019,Unke2021}, while related formulations represent the electronic response through learned Wannier centers~\cite{Zhang2022DPLR}. More recently, the latent Ewald summation was introduced as a related approach
in which a latent per-atom variable enters an Ewald-like long-range energy
and is learned solely from energies and forces, without requiring explicit
charge labels~\cite{cheng2025latent}. Despite their differences, these approaches commonly rely on the same basic principle. Long-range electrostatics is treated explicitly, while machine learning predicts the required material-dependent quantities.

In the present work, we follow this latter strategy and introduce
an explicit long-range electrostatic contribution into the
Graph Atomic Cluster Expansion (GRACE) architecture~\cite{PhysRevX.14.021036}.
We represent the electrostatic charge density through atom-centered
monopoles and dipoles and evaluate its long-range energy using
a reciprocal-space Ewald expression.
Displacements of the monopoles and changes in the atomic dipoles together
determine the polarization response, whose Born effective charges
are supervised directly against \emph{ab initio} linear-response data.
This construction provides a direct connection between the explicit
electrostatic contribution and the material's long-wavelength
polarization properties.

We evaluate the resulting model on solid and liquid \ce{NaCl}, \ce{ZrO2},
water, and the halide perovskite \ce{MAPbI3}. We use LO--TO phonon splittings
as a direct probe of the long-wavelength electrostatic response and test
transferability by evaluating models on supercells substantially larger
than those present during training. We further compare explicit Born
effective charge supervision with training
on energies and forces only and examine how the errors depend on the
training-set size.
Together, these tests assess whether the explicit treatment improves not
only in-domain accuracy, but more importantly the physical behavior of the
model at larger length scales.

\section{Method}
\label{sec:method}

Our approach augments the GRACE architecture~\cite{PhysRevX.14.021036}
with an explicit, physically motivated long-range electrostatic
contribution. A single GRACE layer is strictly local, whereas stacking
multiple layers propagates information across successive atomic
neighborhoods and thereby extends the effective receptive field. Such
multilayer models are therefore semilocal, but they retain a finite
interaction range and do not explicitly impose the asymptotic form of
electrostatic interactions.

We first establish in Sec.~\ref{sec:ddelectrostatics} the connection
between the long-range dipole--dipole response of an insulating system and
its Born effective charges and macroscopic dielectric tensor. This
motivates the use of Born effective charges as direct supervisory targets.
Sec.~\ref{sec:dipole} introduces the GRACE architecture and describes how
we augment it with an explicit long-range electrostatic energy term.
In Sec.~\ref{sec:multipole}, we introduce the atomic monopoles and dipoles
predicted by the model, which determine both the polarization and the
long-range energy. In Sec.~\ref{sec:lrenergy}, they are used to construct
an explicit reciprocal-space electrostatic energy.
Section~\ref{sec:polarization} then describes how Born effective charges
are obtained by differentiating the polarization of the same charge
density with respect to atomic positions and used as training targets, thereby linking the supervised response quantities 
to the potential-energy model. Finally, Sec.~\ref{sec:loto} introduces LO--TO splitting as a diagnostic
for whether an MLIP reproduces the correct electrostatic response in the long-wavelength
limit.

\subsection{Dipole--Dipole Electrostatic Response from Born Effective Charges}
\label{sec:ddelectrostatics}

The Born effective charge tensor describes the change in macroscopic
polarization induced by an atomic displacement at a vanishing macroscopic
electric field $\mathcal{E}$. For an insulating periodic system, the dimensionless Born
effective charge tensor of atom $i$ is defined as
\begin{equation}
Z^{*}_{i,\alpha\beta}
=
\left.
\frac{\Omega}{e}
\frac{\partial P_{\alpha}}
{\partial R_{i,\beta}}
\right|_{\boldsymbol{\mathcal E}=0},
\label{eq:bec_definition}
\end{equation}
where $P_\alpha$ is the macroscopic polarization, $\Omega$ is the unit-cell
volume, $e$ is the elementary charge, and $\alpha$ and $\beta$ denote Cartesian
components. Born effective charges can be evaluated within
density-functional perturbation theory (DFPT) together with the
electronic, or clamped-ion, dielectric tensor
$\boldsymbol{\epsilon}_\infty$~\cite{Gonze_born_1997,Gonze_born_1998}. Unless stated otherwise, all equations are given in Gaussian cgs units.

The Born effective charge is a dynamical response quantity rather than
a static atomic charge. Atomic displacements redistribute charge
without changing its total amount, so the induced charge-density
change has no net monopole component. Equivalently, the Born effective charges satisfy the charge-neutrality sum rule $\sum_i Z^*_{i,\alpha\beta} = 0$~\cite{Gonze_born_1997}. The dipolar contribution of this charge-density change
governs the leading long-wavelength polarization response.
Each atom in the crystal is labeled by a unit-cell index $l$ and a
sublattice index $\kappa$, such that $l\kappa$ denotes atom $\kappa$ in
unit cell $l$, located at the equilibrium position
$\mathbf{R}_{l\kappa}$. Primed indices $l'\kappa'$ label a second atomic
site.
For a small displacement $\mathbf{u}_{l\kappa}$ of atom $\kappa$
in unit cell $l$, the corresponding first-order change in dipole
moment is
\begin{equation}
\mathbf{p}_{l\kappa}
=
e\,\mathbf{Z}_{\kappa}^{*}\mathbf{u}_{l\kappa}.
\label{eq:induced_dipole}
\end{equation}
The dipoles induced by such displacements interact through the dielectric
medium. Consequently, the long-range dipole--dipole contribution to the
harmonic energy, and equivalently to the interatomic force constants, is
determined by the Born effective charge tensors together with the
electronic dielectric tensor~\cite{Gonze_born_1997,Born_Huang_1954}. 

Summing the interaction between the displacement-induced dipoles
over all pairs of distinct sites gives the dipole--dipole contribution
to the potential energy~\cite{Gonze_born_1997,Engel_thesis},
\begin{widetext}
\begin{equation}
U_{dd}
=
\frac{e^2}{2\sqrt{\det\boldsymbol{\epsilon}_{\infty}}}
\sum_{l\kappa,l'\kappa'}'
\left[
\frac{
(\mathbf{Z}_{\kappa}^{*}\mathbf{u}_{l\kappa})^{\top}
\boldsymbol{\epsilon}_{\infty}^{-1}
(\mathbf{Z}_{\kappa'}^{*}\mathbf{u}_{l'\kappa'})
}{
(\mathbf{r}^{\top}\boldsymbol{\epsilon}_{\infty}^{-1}
\mathbf{r})^{3/2}
}
-
3\frac{
\left[
(\mathbf{Z}_{\kappa}^{*}\mathbf{u}_{l\kappa})^{\top}
\boldsymbol{\epsilon}_{\infty}^{-1}\mathbf{r}
\right]
\left[
(\mathbf{Z}_{\kappa'}^{*}\mathbf{u}_{l'\kappa'})^{\top}
\boldsymbol{\epsilon}_{\infty}^{-1}\mathbf{r}
\right]
}{
(\mathbf{r}^{\top}\boldsymbol{\epsilon}_{\infty}^{-1}
\mathbf{r})^{5/2}
}
\right].
\label{eq:Udd_real}
\end{equation}
\noindent where $\mathbf{r}=\mathbf{R}_{l\kappa}-\mathbf{R}_{l'\kappa'}$, the prime
excludes self-interactions, and the factor of $1/2$ accounts for double
counting of the pairwise interactions. This is the interaction of the point
dipoles of Eq.~\eqref{eq:induced_dipole}, screened by the electronic
dielectric tensor $\boldsymbol{\epsilon}_{\infty}$. In reciprocal space,
the same interaction reads
\begin{equation}
U_{dd}
=
\frac{1}{2}
\sum_{l\kappa,l'\kappa'}'
\frac{e^2}{2\pi^2}
\int_{\mathbb{R}^3}
\mathrm{d}^3\mathbf{q}\,
\frac{
\left(
\mathbf{q}^{\top}
\mathbf{Z}_{\kappa}^{*}
\mathbf{u}_{l\kappa}
\right)
\left(
\mathbf{q}^{\top}
\mathbf{Z}_{\kappa'}^{*}
\mathbf{u}_{l'\kappa'}
\right)
}{
\mathbf{q}^{\top}
\boldsymbol{\epsilon}_{\infty}
\mathbf{q}
}
\,e^{i\mathbf{q}\cdot
\left(
\mathbf{R}_{l\kappa}
-
\mathbf{R}_{l'\kappa'}
\right)} .
\label{eq:Udd}
\end{equation}
\end{widetext}
where $\mathbf{q}$ denotes the reciprocal-space wavevector. This form gives
rise to the nonanalytic contribution to the dynamical matrix discussed in
Sec.~\ref{sec:loto}.

The material-specific response is governed by the Born
effective charge tensors $\mathbf{Z}_{\kappa}^{*}$ and the electronic
dielectric tensor $\boldsymbol{\epsilon}_{\infty}$. Thus, within linear
response, these quantities determine the asymptotic long-range
dipole--dipole interaction associated with atomic displacements in a
periodic insulating system.

This connection motivates our use of Born effective charges as explicit
training targets, a strategy also explored in recent related work~\cite{scandolo_2026,kim_cheng_learning_easy}.
Rather than requiring a finite-range machine-learning representation to
infer the long-range dielectric response solely from energies and forces,
we directly supervise the response quantity that determines the dipolar
asymptote and use the same atom-centered quantities to
construct the long-range contribution described below.
\subsection{Machine-Learning Architecture}
\label{sec:dipole}

Our method is implemented within the GRACEMaker framework~\cite{PhysRevX.14.021036}.
GRACE generalizes the Atomic Cluster Expansion (ACE)~\cite{drautz2019atomic}
from atom-centered star graphs to more general graph and tree structures.
This construction retains the systematic body-order expansion and
$\mathrm{E}(3)$ equivariance of ACE while allowing information to propagate
beyond a single local atomic environment through successive graph
interactions~\cite{PhysRevX.14.021036}.

In the present work, we augment the standard GRACE short-range (SR) energy model with an
explicit long-range (LR) electrostatic contribution. The total potential energy
is decomposed as
\begin{equation}
E = E_{\mathrm{SR}} + E_{\mathrm{LR}},
\label{eq:energy_decomposition}
\end{equation}
where $E_{\mathrm{SR}}$ is the conventional GRACE contribution and
$E_{\mathrm{LR}}$ is the explicit electrostatic term introduced here.
The electrostatic term is constructed from atomic monopoles and dipoles
predicted by the model (Sec.~\ref{sec:multipole}).

\subsection{Multipole Representation of the Charge Density}
\label{sec:multipole}

The long-range energy $E_{\mathrm{LR}}$ of Eq.~\eqref{eq:energy_decomposition}
is the long-range part of the electrostatic energy of an atom-centered model
charge density. The polarization is given by the first moment of the same
charge density, and its derivatives yield the Born effective charges
(Sec.~\ref{sec:ddelectrostatics}). A single representation of this charge
density therefore determines both quantities. We write it as an
atom-centered multipole expansion,
\begin{equation}
\rho(\mathbf r)
=
e\sum_i
\left[
Q_i\,\delta(\mathbf r-\mathbf R_i)
-
\mathbf d_i\cdot\nabla\delta(\mathbf r-\mathbf R_i)
+\cdots
\right],
\label{eq:rho_r}
\end{equation}
where $Q_i$ and $\mathbf{d}_i$ are the monopole and dipole moments of atom
$i$ and the ellipsis denotes higher-order multipoles. Since the
long-range response considered here is dipolar in character, we truncate
this expansion at dipole order.

In our approach, the atomic monopoles and dipoles are learned quantities that
depend on the local atomic environment. As in our previous
work~\cite{schmiedmayer_2024_born,schmiedmayer2026scalar}, they are predicted
by the machine-learning model. The atomic dipole moment $\mathbf{d}_i$ is
predicted as an equivariant rank-1 output, and the learned monopole $q_i$ as
an invariant output. The monopole moment $Q_i$ of Eq.~\eqref{eq:rho_r} contains
the learned monopole $q_i$ and a fixed species-dependent contribution, which
is introduced below. In our previous work, these
atomic quantities were used to represent the polarization. In the present
work, they additionally enter the long-range electrostatic energy
(Sec.~\ref{sec:lrenergy}), so that the explicit long-range energy and the
supervised Born effective charges share a common machine-learned
representation.

Depending on which learned quantities are included, this yields a
dipole-only representation ($q_i=0$), a monopole-only representation
($\mathbf{d}_i=0$), or the combined representation. Related monopole and dipole
representations have been used in previous long-range machine-learning
approaches~\cite{cheng2025latent,anstine2023machine,cheng_polarizable_multipoles,scandolo_2026}.
In our previous work, the dipole-only and combined representations yielded
systematically more accurate Born effective charges than the monopole-only
representation when Born effective charges were used as training
targets~\cite{schmiedmayer2026scalar}. For the GRACE models used here, the
combined representation likewise gives the most accurate Born effective charges or is as accurate as the
dipole representation when Born effective charges are used as training
targets (Sec.~\ref{sec:zro_bec}). Unless stated otherwise, we therefore use the dipole-only representation,
which gave the best balance between accuracy and model simplicity, and, for
\ce{ZrO2}, the combined representation (Sec.~\ref{sec:cd_zro2}). All three representations
are compared in Sec.~\ref{sec:zro_bec}.

We previously found~\cite{schmiedmayer2026scalar} that the
diagonal components of the Born effective charge tensor contain a
comparatively large, approximately isotropic contribution that is more
difficult to reproduce accurately within the dipole-based representation. We found that this issue persists for GRACE models.
Moving a monopole changes the dipole moment along the direction
of displacement, giving an isotropic contribution to the Born
effective charge tensor. We therefore add a fixed, species-dependent monopole
$\bar q_s$ to the learned monopole, $Q_i=\bar q_{s_i}+q_i$, where $s_i$ denotes
the chemical species of atom $i$. This allows the learned dipoles to describe
the remaining environment-dependent response. We define $\bar{q}_s$ as the mean isotropic component of the
\emph{ab initio} Born effective charge tensors for species $s$ in the respective dataset,
\begin{equation}
\bar{q}_s
=
\left\langle
\frac{1}{3}
\operatorname{Tr}
\mathbf{Z}^{*}_{i}
\right\rangle_{i\in s}.
\label{eq:qbar}
\end{equation}
Since the reference Born effective charges satisfy the charge-neutrality sum
rule of Sec.~\ref{sec:ddelectrostatics}, the fixed monopoles sum to zero in each
structure and do not introduce a net charge.

\subsection{Long-Range Electrostatic Energy}
\label{sec:lrenergy}

The Fourier transform of the charge density of Eq.~\eqref{eq:rho_r},
expressed in units of $e$, is
\begin{equation}
\rho(\mathbf{G})=\sum_i\left(Q_i+i \mathbf{G}\cdot\mathbf{d}_i\right)e^{i\mathbf{G}\cdot\mathbf{R}_i},
\label{eq:rho_G}
\end{equation}
where $\mathbf{G}$ is a reciprocal-lattice vector and
$Q_i=\bar q_{s_i}+q_i$ as stated in Sec.~\ref{sec:multipole}. For the model without
learned monopoles, $q_i=0$, while the fixed species-dependent contributions
$\bar q_{s_i}$ are retained.

The corresponding long-range electrostatic energy is evaluated through the
reciprocal-space Ewald expression~\cite{ewald1921berechnung}
\begin{equation}
E_{\mathrm{LR}}=\frac{2\pi e^2}{\Omega}\sum_{\mathbf{G}\neq 0}\frac{\left|\rho(\mathbf{G})\right|^2}{|\mathbf{G}|^2}\exp\!\left(-{\sigma^2|\mathbf{G}|^2}\right),
\label{eq:ewald_energy}
\end{equation}
where $\Omega$ is the unit-cell volume. The factor
$\exp(-\sigma^2|\mathbf{G}|^2)$ corresponds to broadening each
$\rho(\mathbf{G})$ by $\exp(-\sigma^2|\mathbf{G}|^2/2)$, i.e., to replacing
the point multipoles by Gaussian distributions of width $\sigma$.
Equivalently, $\exp(-\sigma^2|\mathbf{G}|^2)/|\mathbf{G}|^2$ can be viewed
as a long-range Coulomb kernel.
In practice, the
sum is truncated at a finite reciprocal-space cutoff $k_{\max}$, as
described in Sec.~\ref{sec:Computational}. The $\mathbf{G}=0$ term is
excluded, which corresponds to conducting (tinfoil) boundary conditions~\cite{deleeuw1980simulation},
i.e., a vanishing macroscopic electric field. The electronic dielectric screening is incorporated through screened Born
effective charges~\cite{cheng2025latent},
\begin{equation}
\mathbf{Z}^{*,\mathrm{scr}}=\frac{\mathbf{Z}^{*}}{\sqrt{\bar{\varepsilon}_{\infty}}},
\end{equation}
where $\bar{\varepsilon}_{\infty}$ is the mean diagonal component of the
electronic dielectric tensor, averaged over all structures in the
corresponding dataset. This treatment approximates the generally
anisotropic and configuration-dependent dielectric tensor by a
system-specific scalar average. For the SR+LR model, both the
environment-dependent Born effective charge targets and the fixed
species-dependent contributions $\bar{q}_s$ are divided by
$\sqrt{\bar{\varepsilon}_{\infty}}$.

\subsection{Polarization and Born Effective Charges}
\label{sec:polarization}

The total dipole moment of the simulation cell is the first moment of the
charge density of Eq.~\eqref{eq:rho_r},

\begin{equation}
\mathbf{M}
=
e\sum_i
\left[
Q_i\,\mathbf{R}_i
+
\mathbf{d}_i
\right],
\label{eq:combined}
\end{equation}
and the corresponding intensive polarization is
\begin{equation}
\mathbf{P}
=
\frac{\mathbf{M}}{\Omega},
\label{eq:polarization}
\end{equation}
where $\Omega$ is the volume of the simulation cell. The monopole term
depends on the choice of coordinate origin unless the total charge
$Q_{\mathrm{tot}}=\sum_i Q_i$ is conserved and is ill-defined under periodic
boundary conditions~\cite{schmiedmayer2026scalar}. We therefore never
evaluate Eq.~\eqref{eq:combined} itself, but only its derivative with
respect to the atomic positions, i.e., the Born effective charges, which can be
written in terms of relative position vectors, as shown below.

As introduced in Sec.~\ref{sec:ddelectrostatics}, the Born effective charge
tensor is defined as the derivative of the macroscopic polarization with
respect to an atomic displacement.  Since $\mathbf{P}=\mathbf{M}/\Omega$, the Born
effective charge tensor can equivalently be obtained from
$Z^{*}_{i,\alpha\beta}=e^{-1}\partial M_\alpha/\partial R_{i,\beta}$,
with $\mathbf{M}$ given by Eq.~\eqref{eq:combined}.
Following Ref.~\cite{schmiedmayer2026scalar}, we evaluate the derivative of
the monopole term with relative position vectors. For the learned monopoles
$q_i$ and dipoles $\mathbf{d}_i$, this yields
\begin{equation}
Z^{*}_{i,\alpha\beta}
=
q_i\,\delta_{\alpha\beta}
+
\sum_{j}
\left(R_{j,\alpha}-R_{i,\alpha}\right)
\frac{\partial q_j}{\partial R_{i,\beta}}
+
\sum_j
\frac{\partial d_{j,\alpha}}
{\partial R_{i,\beta}}.
\label{eq:bec_ml}
\end{equation}
Because Eq.~\eqref{eq:bec_ml} depends only on relative atomic positions,
it is invariant under a uniform translation of the entire system. The
monopole term therefore provides an additional degree of
freedom in the polarization representation while preserving the required
translational invariance.
For a conserved total charge, Eq.~\eqref{eq:bec_ml} coincides with the
derivative of Eq.~\eqref{eq:combined}, apart from the constant contribution
$\bar q_s\delta_{\alpha\beta}$ of the fixed monopoles of Eq.~\eqref{eq:qbar}. Summing Eq.~\eqref{eq:bec_ml} over all
atoms gives $\sum_i Z^*_{i,\alpha\beta} = Q_{\mathrm{tot}}\,\delta_{\alpha\beta} - \sum_i
R_{i,\alpha}\,\partial Q_{\mathrm{tot}}/\partial R_{i,\beta}$, so the charge-neutrality sum
rule of Sec.~\ref{sec:ddelectrostatics} requires the learned monopoles to be
neutral and conserved under atomic displacements~\cite{schmiedmayer2026scalar}.
We encourage this through a dimensionless charge-neutrality penalty added to
the training loss,
\begin{equation}
\mathcal{L}_Q = \frac{1}{N_n}\sum_{n}
\left(\frac{\sum_{i\in n} q_i}{\sum_{i\in n} |q_i|}\right)^2 ,
\label{eq:neutrality_loss}
\end{equation}
where the sums go over the atoms of structure $n$ and $N_n$ is the number
of structures in a batch. 
For the dipole-only representation, the sum rule is
satisfied exactly.

The derivatives in Eq.~\eqref{eq:bec_ml} are evaluated by automatic
differentiation, and the resulting Born effective charge tensors are
included as explicit training targets together with energies and forces.
Born effective charges are reported in units of $|e|$, consistent with the
\emph{ab initio} reference values obtained from the Vienna Ab initio Simulation Package (VASP)~\cite{kresse1993ab,kresse1994norm,kresse1996efficiency}.

The fixed monopoles $\bar q_s$ contribute $\bar q_s\delta_{\alpha\beta}$ to
the Born effective charges. We therefore define the shifted training target as
\begin{equation}
\widetilde{Z}^{*}_{i,\alpha\beta}
=
Z^{*}_{i,\alpha\beta}
-
\bar{q}_{s_i}\delta_{\alpha\beta}.
\label{eq:bec_shift}
\end{equation}
The model is trained on $\widetilde{\mathbf{Z}}^{*}$, while the full Born
effective charge tensor is recovered by restoring the fixed
species-dependent contribution.
This decomposition allows the machine-learning model to focus on the
environment-dependent part of the Born effective charge tensor while the
dominant approximately isotropic species-dependent contribution is treated
explicitly.

\subsection{LO--TO Splitting}
\label{sec:loto}

In polar insulating materials, long-wavelength optical vibrations can
generate a macroscopic electric field. This gives rise to a splitting
between longitudinal optical (LO) and transverse optical (TO) phonon
branches near the Brillouin-zone center. For a longitudinal mode, the
displacement-induced polarization has a component parallel to the
wavevector and generates a macroscopic electric field that provides an
additional restoring force. For a transverse mode, this macroscopic
longitudinal field vanishes in the $\mathbf{q}\rightarrow 0$ limit.
Consequently, the LO and TO frequencies approach different values near
$\Gamma$~\cite{Born_Huang_1954,lyddane1941polar}.

In the harmonic approximation, this effect appears as a nonanalytic
contribution to the dynamical matrix. In the long-wavelength limit, the
dynamical matrix can be written as~\cite{pick1970phonon,Gonze_born_1997}
\begin{equation}
D_{\alpha\beta}^{\kappa\kappa'}(\mathbf{q})
=
D_{\alpha\beta}^{\kappa\kappa',\mathrm{SR}}(\mathbf{q})
+
\frac{4\pi e^2}
{\Omega\sqrt{M_\kappa M_{\kappa'}}}
\frac{
(\mathbf{q}\cdot\mathbf{Z}^{*}_{\kappa})_{\alpha}
(\mathbf{q}\cdot\mathbf{Z}^{*}_{\kappa'})_{\beta}
}{
\mathbf{q}\cdot
\boldsymbol{\epsilon}_{\infty}
\cdot\mathbf{q}
},
\label{eq:dynmat}
\end{equation}
where $M_\kappa$ denotes the atomic mass.
The first term contains the analytic short-range contribution to the
dynamical matrix, whereas the second term contains the long-range
dipole--dipole interaction.

The second term in Eq.~\eqref{eq:dynmat} is the nonanalytic long-range
electrostatic contribution to the dynamical matrix. It depends on the
direction $\hat{\mathbf q}=\mathbf q/|\mathbf q|$ through the coupling of
the Born effective charges to the long-wavelength electric field. For modes
with a finite longitudinal polarization, this contribution modifies the
harmonic force constants and can shift the corresponding phonon frequencies
relative to transverse modes, giving rise to LO--TO splitting in polar
materials~\cite{pick1970phonon,Gonze_born_1997}.

The nonanalytic behavior in reciprocal space originates from the
long-ranged dipole--dipole interaction in real space. In a finite-supercell
calculation, only a finite portion of this real-space interaction can be
represented, and the nonanalytic limit therefore cannot be reproduced
exactly. Increasing the supercell size, however, retains the dipolar force
constants over progressively larger distances and thereby improves the
description of the phonon dispersion at increasingly long wavelengths. A
characteristic wavevector scale associated with a supercell of linear
dimension $L$ is $|\mathbf q|\sim2\pi/L$. Thus, increasing the supercell
size progressively resolves more of the long-wavelength behavior
associated with the nonanalytic contribution at finite $\mathbf q$.

For an MLIP, however, the real-space range of the predicted force constants
is determined by the effective interaction range of the model. Evaluating
the same potential in a larger supercell does not extend this intrinsic
range. Increasing the supercell size therefore probes the model at
progressively longer wavelengths without changing the spatial range of the
interactions represented by the potential.

We use LO--TO splitting in Sec.~\ref{sec:Results} as a diagnostic of how
the different machine-learning models represent the long-wavelength
electrostatic response. No a posteriori long-range correction is applied,
so that the observed phonon behavior arises entirely from the interactions
predicted by each MLIP.

\section{Results}
\label{sec:Results}

We validate our approach on five systems spanning different bonding
environments and manifestations of long-range electrostatics: solid and
liquid \ce{NaCl}, \ce{ZrO2}, \ce{H2O}, and the halide perovskite
\ce{MAPbI3}.

Solid \ce{NaCl} is the ``simplest'' system considered here in which long-range
electrostatics directly determine a measurable property, namely the
LO--TO phonon splitting. For liquid \ce{NaCl}, we examine transferability
to system sizes beyond the training domain and compare the explicit
long-range treatment against a deeper, two-layer GRACE architecture.

\ce{ZrO2} provides a structurally more complex test case spanning several
polymorphs. Here, we additionally compare explicitly supervised Born
effective charges against those recovered implicitly from training on energies and forces alone as done in Ref.~\cite{cheng2025latent}.

\ce{H2O} introduces local dipoles, providing a regime distinct from the ionic solids
and liquids considered above. We likewise use this system to test
transferability to larger supercells.

Finally, \ce{MAPbI3} is a structurally complex polar semiconductor~\cite{jinnouchi2019phase} for
which we examine size transferability, the dependence on the training-set size,
and, as for \ce{ZrO2}, the comparison between explicitly supervised and
implicitly recovered Born effective charges.

Across all systems, we evaluate the accuracy of the predicted Born
effective charges against \emph{ab initio} reference values and compare
energy and force errors between the different machine-learning models.
Dataset generation and training protocols for each system are described in
the Computational Details (Sec.~\ref{sec:Computational}).
\subsection{Accuracy Relative to the Short-Range Baseline}
\label{sec:rmse}

For all five systems, we compare the SR+LR model against the SR baseline using the
root-mean-square errors (RMSEs) in energies and forces on the held-out
test sets. For the SR+LR models, we additionally evaluate the
predicted Born effective charges against the corresponding
\emph{ab initio} reference values. All results are summarized in
Table~\ref{tab:ml_fit}.

The explicit long-range contribution improves the force accuracy for all
systems considered, although the magnitude of the improvement varies
substantially. The largest relative improvement is observed for liquid
\ce{NaCl}, where the force RMSE decreases from
$31.7$ to $6.7\,\mathrm{meV/\text{\AA}}$, accompanied by a reduction in
the energy RMSE from $0.87$ to $0.27\,\mathrm{meV/atom}$.
For solid \ce{NaCl} and \ce{H2O}, the SR+LR model likewise reduces the force
error substantially, while the corresponding changes in energy RMSEs are
small. For \ce{ZrO2}, the force RMSE decreases from
$62.1$ to $45.4$$\,\mathrm{meV/\text{\AA}}$ and the energy RMSE
from $0.98$ to $0.66\,\mathrm{meV/atom}$.
For \ce{MAPbI3}, the in-domain improvement is moderate. The
SR and SR+LR models yield energy RMSEs of
$0.44$$\,\mathrm{meV/atom}$ and $0.25$$\,\mathrm{meV/atom}$ and force RMSEs of
$12.8$ and $9.7$$\,\mathrm{meV/\text{\AA}}$, respectively.

Overall, the inclusion of the explicit long-range contribution improves the
force accuracy more consistently than the energy accuracy, although the
magnitude of the improvement varies between systems. This is consistent with
the long-range term contributing only a small fraction of the total
interaction energy. In addition, under finite-temperature Boltzmann
sampling, large displacements along high-frequency modes occur only rarely,
so the corresponding regions of the potential-energy surface are only
weakly represented in the training and test data. The resulting
in-domain errors therefore mainly reflect the configurations that are most
frequently sampled and may not be particularly sensitive to differences in
the long-range behavior. We therefore probe size transferability and
lattice-dynamical properties as more direct tests of how well the different
models capture the underlying long-range interactions.

\subsection{Size Transferability}
\label{sec:size_extensivity}

A model can achieve high accuracy on the finite cells represented in the training data while still failing to reproduce the correct long-range behavior. In the training cells, contributions associated with interactions extending beyond the effective range of a short-range model may be too small, or insufficiently varied, to be distinguished from the local contributions captured by the model. Consequently, accurate predictions at the training-cell sizes do not
necessarily determine how the model behaves for substantially larger
systems, where long-range contributions can become more pronounced.

To test transferability across system size, we evaluate the trained models
for liquid \ce{NaCl}, \ce{H2O}, and \ce{MAPbI3} on supercells larger than
any included during training. These systems were selected because
larger-cell configurations representative of the same physical regimes as
the training data were available. The corresponding errors are summarized
in Table~\ref{tab:ml_fit} and are also visualized in
Fig.~\ref{fig:rmse_comparison}. 

Before we continue, a few points need to be emphasized. Firstly, in the absence of long-range correlation effects, errors in the total energy should increase as the square root of the number of atoms in the cell ($N$). Therefore, in the absence of long-range correlation effects, the displayed errors per atom should decrease like $1/{\sqrt N}$ \cite{Liu2022Zirconia}. Similarly, force errors should remain constant in the absence of relevant long-range interactions. Furthermore, energies can be prone to overfitting, meaning that trends in energies are not always entirely conclusive. Therefore, we suggest focusing mainly on force errors. An increase in force errors suggests that the model is failing to recover relevant long-range effects.

\subsubsection{Liquid NaCl}
\label{sec:size_nacl_liquid}

We first assess the size transferability for liquid \ce{NaCl} by evaluating
models trained on 128-atom cells on 256-atom configurations.

For the single-layer SR model, the force RMSE increases from
$31.7\,\mathrm{meV/\text{\AA}}$ on the 128-atom test set to
$47.0\,\mathrm{meV/\text{\AA}}$ on the 256-atom cells. By contrast, the
SR+LR model changes only modestly, from
$6.7$ to $8.2\,\mathrm{meV/\text{\AA}}$. The energy RMSE of the SR+LR
model remains similarly stable, changing from $0.27$ to
$0.21\,\mathrm{meV/atom}$, while the Born effective charge RMSE increases
only slightly from $12.1$ to $13.7\,\mathrm{m}|e|$.

\begin{figure}[htbp]
    \centering
    \includegraphics[width=\columnwidth]{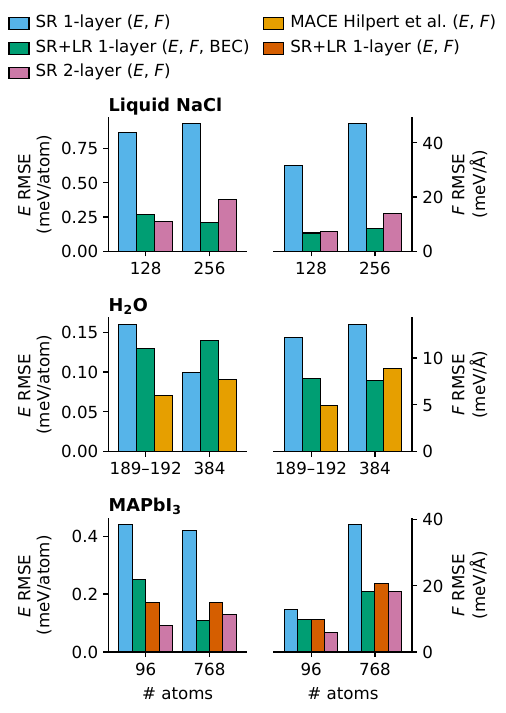}
    \caption{RMSEs of energies ($E$) and forces ($F$) for liquid \ce{NaCl}, \ce{H2O}, and \ce{MAPbI3}, evaluated for
    two different system sizes. The quantities in parentheses
in the legend indicate the training targets, where BEC denotes the Born
effective charge tensor. For liquid \ce{NaCl}, we compare the 1-layer
short-range model (SR), the 1-layer combined short- and long-range model
(SR+LR) trained with BEC supervision, and the 2-layer SR model. For
\ce{MAPbI3}, we additionally compare an SR+LR model trained using only
energy and force labels, without explicit BEC supervision. For \ce{H2O},
the SR and BEC-supervised SR+LR models are compared with the MACE model
reported by Hilpert et al.~\cite{Hilpert}. The larger system size shown for each material
was not represented during training.}
    \label{fig:rmse_comparison}
\end{figure}

To distinguish the effect of an explicit LR interaction from that
of simply increasing the effective receptive field, we additionally
trained a two-layer GRACE model without the long-range term (denoted SR 2-layer in Fig. \ref{fig:rmse_comparison}). On the
128-atom test set, this model achieves the lowest energy error of the three
architectures, $0.22\,\mathrm{meV/atom}$, and a force
RMSE of $7.3\,\mathrm{meV/\text{\AA}}$. On the 256-atom cells, however, these errors increase to
$0.38~\mathrm{meV/atom}$ and $14.0~\mathrm{meV/\text{\AA}}$,
respectively, much larger than the corresponding SR+LR errors for both energies
and forces.

Thus, although the 2-layer GRACE model is similarly accurate for the
training-cell size, its errors increase markedly when evaluated on the
larger cells. The SR+LR model, in contrast, retains nearly the same accuracy
across the two system sizes, indicating improved transferability with
respect to cell size.

\subsubsection{\ce{H2O}}
\label{sec:size_H2O}
We next evaluate the \ce{H2O} models on the larger 128-molecule
\ce{H2O} supercells from Ref.~\cite{Hilpert}, described in
Sec.~\ref{sec:cd_H2O}. Compared with the smaller test cells, the force RMSE
of the SR+LR model remains essentially stable, decreasing slightly from
$7.8$ to $7.6\,\mathrm{meV/\text{\AA}}$, whereas that of the SR model
increases from $12.2$ to $13.6\,\mathrm{meV/\text{\AA}}$. On the larger
cells, the energy RMSEs are $0.10\,\mathrm{meV/atom}$ for the SR model and
$0.14\,\mathrm{meV/atom}$ for the SR+LR model, and the Born effective charge
RMSE of the SR+LR model changes only slightly from $6.0$ to $6.1\,\mathrm{m}|e|$.

For comparison, the two-layer MACE models of Ref.~\cite{Hilpert} achieve
energy and force RMSEs of $0.07\,\mathrm{meV/atom}$ and
$4.9\,\mathrm{meV/\text{\AA}}$, respectively, on the smaller cells. On the
larger supercells, the corresponding errors increase to
$0.09\,\mathrm{meV/atom}$ and $8.9\,\mathrm{meV/\text{\AA}}$. The MACE model
is therefore more accurate on the smaller cells, but its force error
increases substantially when transferred to the larger supercells.

These results indicate that the explicit long-range treatment improves
the robustness of the model with respect to system size also for liquid
\ce{H2O}, although the effect is less pronounced than for liquid \ce{NaCl}.

\subsubsection{\ce{MAPbI3}}
\label{sec:size_mapbi3}

To assess transferability beyond the training-cell size, we evaluated the
trained models on a dataset of 150 $4\times4\times4$ \ce{MAPbI3}
supercells~\cite{schmiedmayer_efg}, containing 768 atoms each.

On the $2\times2\times2$ test set containing 96 atoms per cell, the SR+LR model obtains moderate improvements in energies and forces compared to the one-layer SR model, with errors in energies of $0.44$ and $0.25\,\mathrm{meV/atom}$ and forces of $12.8$ and $9.7\,\mathrm{meV/\text{\AA}}$, respectively.
The SR+LR model yields a
Born effective charge RMSE of $19.3\,\mathrm{m}|e|$. The SR+LR model trained without Born effective charges
achieves a slightly lower energy error of $0.17\,\mathrm{meV/atom}$ and a
similar force error of $9.8\,\mathrm{meV/\text{\AA}}$. The two-layer SR model is the
most accurate on these cells, with an energy RMSE of
$0.09\,\mathrm{meV/atom}$ and a force RMSE of
$5.9\,\mathrm{meV/\text{\AA}}$.

On the larger $4\times4\times4$ cells containing 768 atoms, the one-layer
SR model yields an energy RMSE of $0.42\,\mathrm{meV/atom}$ and a force
RMSE of $38.4\,\mathrm{meV/\text{\AA}}$, whereas the SR+LR model achieves
$0.11\,\mathrm{meV/atom}$ and $18.1\,\mathrm{meV/\text{\AA}}$,
respectively. For the two-layer SR model, the energy
RMSE increases slightly to $0.13\,\mathrm{meV/atom}$, while the force RMSE rises to
$18.1\,\mathrm{meV/\text{\AA}}$.

Both SR+LR
models show a smaller increase in force error than either SR model and
substantially outperform the one-layer SR model on the larger cells. The
two-layer SR model matches the LR models' force accuracy on those cells,
but its force error increases more significantly relative to its performance on
the smaller cells. In contrast, the energy errors remain low across cell
sizes for all models.

Born effective charges were not evaluated for the $4\times4\times4$
supercells, since the associated computational cost would have been
large.

\subsubsection{Summary Size Transferability}

Taking a bird's-eye view of the results for the forces only, we can observe that the SR models always show a significant increase in force errors from the small to the large cell (blue bars). Similarly, the SR two-layer models and MACE demonstrate a comparable increase in forces, albeit from a much smaller initial error. The SR+LR models are entirely robust, even when large cells are not included in the training process. \ce{MAPbI3} is somewhat of an exception, since force errors always increase regardless of the model, but more so for the 1-layer and 2-layer SR models. Clearly, some long-range interaction is entirely missing from the training data on small cells. We suspect these are long-range elastic effects related to the concerted
rotation and tilt of octahedra, something to be mindful of in future
training of MLIPs and simulations of perovskites.

\subsection{LO--TO Splitting}
\label{sec:loto_results}
Following the discussion in Sec.~\ref{sec:loto}, we use the phonon
dispersion near the Brillouin-zone center to assess whether the different
models reproduce the long-wavelength electrostatic response. We focus on
solid \ce{NaCl} and \ce{ZrO2}, for which LO--TO splitting is well
established and therefore provides a distinctive benchmark for long-range
electrostatics. \ce{NaCl} serves as a simple high-symmetry ionic reference,
whereas the different polymorphs of \ce{ZrO2} provide structurally more
complex and lower-symmetry test cases. We do not include \ce{MAPbI3} in
this analysis because its soft and strongly anharmonic lattice dynamics,
together with the molecular degrees of freedom of the MA cation, complicate
the interpretation of harmonic phonon dispersions as a direct probe of
long-range electrostatics. Full phonon band structures for \ce{NaCl} and
\ce{ZrO2} were calculated using Phonopy~\cite{TOGO20151,TOGO_2023}.

For the SR+LR model, phonon frequencies are evaluated at wavevectors
commensurate with the supercell used for the finite-displacement
calculation. As discussed in Sec.~\ref{sec:loto}, no a posteriori nonanalytic
long-range correction is applied. The phonon dispersions
therefore reflect only the interactions predicted directly by the
corresponding MLIP using huge supercells. 

\subsubsection{Solid NaCl}
\label{sec:loto_nacl}
\label{sec:results_loto}
\begin{figure}
    \centering
    \includegraphics[width=\columnwidth]{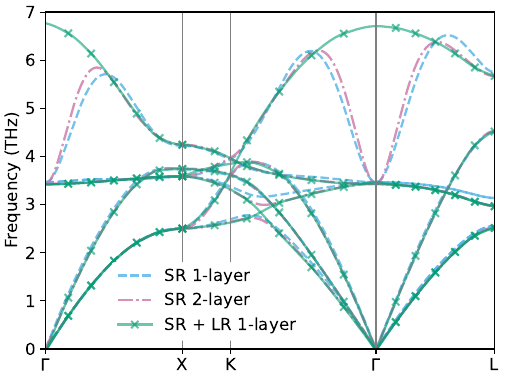}
    \caption{Phonon band structures of solid \ce{NaCl} calculated with
Phonopy~\cite{TOGO20151,TOGO_2023} using a $12\times12\times12$ supercell for the single-layer SR GRACE model, the 2-layer SR GRACE model, and the SR+LR GRACE model. The explicit long-range contribution is required
to recover the LO--TO splitting near $\Gamma$.
}
    \label{fig:NaCl_phonons}
\end{figure}

Figure~\ref{fig:NaCl_phonons} compares the phonon band structure of solid
\ce{NaCl} obtained with the single-layer SR model, the 2-layer SR model 
and the SR+LR model. 

The phonons were evaluated using a $12\times12\times12$ supercell
constructed from the two-atom primitive cell, corresponding to 3456 atoms.
As noted above, the SR+LR phonon frequencies are evaluated only at the commensurate wavevectors accessible for the chosen supercell. For visualization of the dispersion curves, these discrete frequencies are connected by spline interpolation in Fig. \ref{fig:NaCl_phonons}.

The single-layer SR model does not reproduce the LO--TO splitting near
$\Gamma$. The 2-layer GRACE model differs only modestly from the single-layer model,
with the clearest improvement in the highest optical branch, while the
LO--TO splitting near $\Gamma$ remains largely unresolved. In contrast, the SR+LR model recovers the distinct
longitudinal and transverse optical branches approaching the zone center.

This comparison shows that extending the semilocal receptive field improves
the description of the phonon spectrum only marginally and is not sufficient to recover
the long-wavelength behavior associated with the dipolar electrostatic
interaction. The explicit long-range contribution is required to obtain
the LO--TO splitting.

\subsubsection{\ce{ZrO2}}
\label{sec:loto_zro2}
\begin{figure*}
    \centering
    \includegraphics[width=\textwidth]{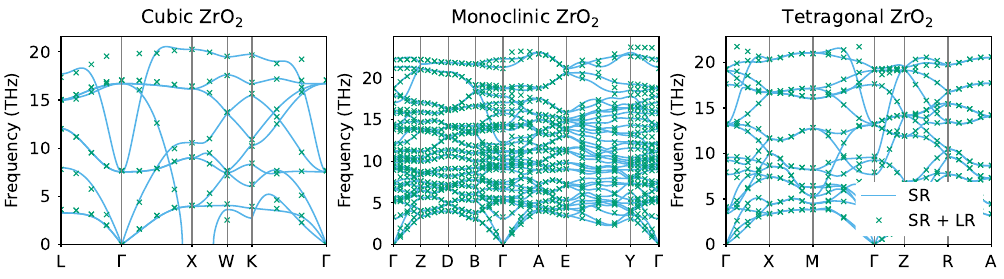}
    \caption{
    Phonon band structures of cubic, monoclinic and tetragonal \ce{ZrO2}
    obtained using the single-layer SR GRACE model and the SR+LR
    GRACE model. The inclusion of the explicit long-range electrostatic
    contribution recovers the LO--TO splitting. For the SR+LR model, phonon frequencies are shown
    at the wavevectors commensurate with the supercell used in the
    finite-displacement calculation.}
    \label{fig:ZrO2_phonons}
\end{figure*}
Figure~\ref{fig:ZrO2_phonons} shows the phonon band structures of the
cubic, monoclinic and tetragonal phases of \ce{ZrO2}. For all three
phases, the phonons were evaluated using $8\times8\times8$ supercells
constructed from the corresponding 12-atom unit cells, resulting in
6144 atoms in each case. This provides a stringent test of the models
well beyond the 96-atom configurations used for training
(Sec.~\ref{sec:cd_zro2}).
Across all three polymorphs, the SR+LR model reproduces the LO--TO splitting
near $\Gamma$, demonstrating
the importance of the explicit long-range contribution for the optical
phonon response.

\subsection{Training with and without Born Effective Charge Supervision}
\label{sec:zro_bec}
\begin{figure*}
    \centering
    \includegraphics[width=\textwidth]{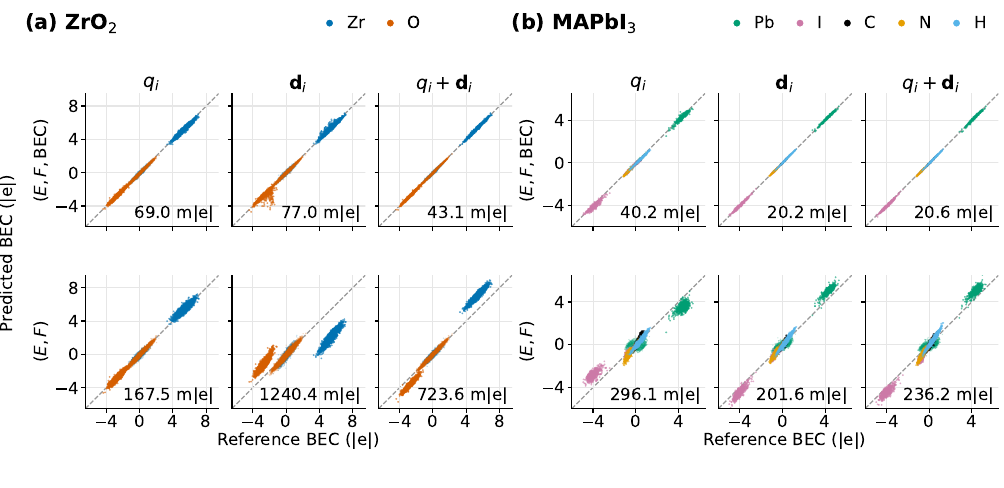}
    \caption{Predicted versus reference Born effective charges for (a) \ce{ZrO2}
and (b) \ce{MAPbI3}. The columns show the learned representation, i.e., atomic
monopoles $q_i$, atomic dipoles $\mathbf{d}_i$, and their combination $q_i + \mathbf{d}_i$. In the
top rows, the models are trained on energies, forces, and Born effective
charges $(E, F, \mathrm{BEC})$. In the bottom rows, they are trained on energies and
forces only $(E, F)$. Tensor components are colored by
element. Born effective charge RMSEs are given in each panel. For each system, all models are trained on the same data split. Each model is one member of the corresponding committee in
Table~\ref{tab:ml_fit}.}
    \label{fig:zro_bec}
\end{figure*}

Our approach uses Born effective charges as explicit training labels
in addition to energies and forces. An alternative is to infer the
quantities entering the long-range electrostatic energy indirectly from
energies and forces, without direct supervision of the Born effective charge
tensor~\cite{cheng2025latent}. This approach is motivated by the formal
connection between the long-range dipolar energy and the Born effective
charges established in Sec.~\ref{sec:ddelectrostatics}.

To assess how accurately the Born effective charges can be recovered without
direct supervision, we trained models for \ce{ZrO2} and \ce{MAPbI3} on
energies, forces, and Born effective charges $(E, F, \mathrm{BEC})$  and on energies and
forces only $(E, F)$. For both training modes, we compare the three
representations of Sec.~\ref{sec:multipole}: monopoles $q_i$, dipoles
$\mathbf{d}_i$, and their combination. Since the fixed monopoles $\bar{q}_s$
are obtained from the reference Born effective charges, the models trained
on $(E, F)$ use the same architecture and representations but do not use the
fixed monopoles ($\bar{q}_s = 0$). \ce{ZrO2} is a particularly demanding test because its Born effective
charges are large and vary substantially between atomic environments and
the three polymorphs in the dataset. Figure~\ref{fig:zro_bec} compares the
predicted Born effective charges with the \emph{ab initio} reference values
for all models.

With Born effective charge supervision, all three representations reproduce
the reference values closely (Fig.~\ref{fig:zro_bec}). The combined
representation gives the most accurate Born effective charges for \ce{ZrO2}. For \ce{MAPbI3}, the
dipole-only and combined representations are equally accurate, and both are
more accurate than monopoles only.

Without supervision, the Born effective charge errors are substantially
larger for all representations (Fig.~\ref{fig:zro_bec}). The energy and
force errors, in contrast, remain comparable to those of the supervised
models (Table~\ref{tab:ml_fit}).
The combined representation also no longer gives the most
accurate Born effective charges (Fig.~\ref{fig:zro_bec}). For \ce{ZrO2}, adding dipoles to the
learned monopoles increases the Born effective charge error about fourfold. At
the same time, this combined model has the lowest force error of the models
trained on $(E, F)$ (Table~\ref{tab:ml_fit}). For \ce{MAPbI3}, the dipole-only
representation gives the lowest Born effective charge error, consistent with
Ref.~\cite{cheng_polarizable_multipoles}. Thus, without Born effective charge
labels, the energy and force errors do not indicate which representation
reproduces the Born effective charges best.

\subsection{Dependence on Training-Set Size}
\label{sec:data_efficiency}

\begin{figure*}[t]
\centering
\includegraphics[width=\textwidth]{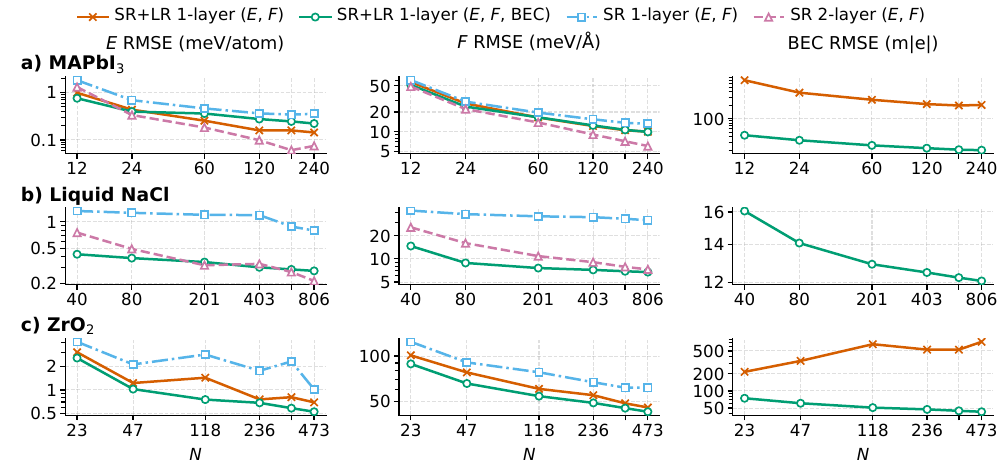}
\caption{Learning curves for \ce{MAPbI3}, liquid \ce{NaCl}, and
\ce{ZrO2}, showing energy ($E$), force ($F$), and Born effective charge
(BEC) root-mean-square errors as functions of the number of training
structures. The SR+LR models use the same representation with and without
Born effective charge supervision (monopoles and dipoles for \ce{ZrO2},
dipoles otherwise). Each point is one model evaluated on the same test set. For the full
training set, this model is one member of the corresponding committee in
Table~\ref{tab:ml_fit}.}
\label{fig:learning_curves}
\end{figure*}

Figure~\ref{fig:learning_curves} shows the energy, force, and Born effective
charge errors of the SR and SR+LR models for \ce{MAPbI3}, liquid \ce{NaCl},
and \ce{ZrO2} as functions of the number of training structures.

For all three systems, the SR+LR model trained with Born effective charges
has lower force errors than the one-layer SR model at all training-set sizes.
The difference is largest for liquid \ce{NaCl}, where the force error of the
SR+LR model is three to five times smaller. Trained on only 40 structures, the
SR+LR model already has lower energy and force errors than the one-layer SR
model trained on the full dataset. 

The two-layer SR model reaches lower \textit{in-domain} errors than the
one-layer SR model. For \ce{MAPbI3}, it has the lowest energy and force errors
of all models from 24 training structures on. For liquid \ce{NaCl}, its energy
error is comparable to that of the SR+LR model, while the SR+LR model retains
the lowest force error. As shown by the size-transferability tests in
Sec.~\ref{sec:size_extensivity} and the phonon results in
Sec.~\ref{sec:loto_results}, these low \textit{in-domain} errors do not imply
that the two-layer SR model describes the long-range interaction correctly.
Learning curves evaluated on the training cell size are therefore not
sufficient to assess the long-range description.

The SR+LR models trained with and without Born effective charges reach similar
force errors for \ce{MAPbI3}, and the model trained without them has a slightly
lower energy error for larger training sets. For \ce{ZrO2}, the model trained
without Born effective charges has slightly larger energy and force errors at
all training-set sizes. The largest difference between the two models is
found in the Born effective charges. With supervision, the Born effective
charge error decreases steadily with the training-set size for all systems.
Without supervision, it remains about ten times larger for \ce{MAPbI3}. For
\ce{ZrO2}, it even increases with the training-set size, from about three to
seventeen times the error of the supervised model, because the predicted Born effective charges become systematically too
large, by about $30\,\%$ for the full dataset.

Overall, the explicit LR contribution lowers the force errors relative to the
equivalent one-layer SR model at all training-set sizes, most strongly for
liquid \ce{NaCl}. Born effective charge supervision does not systematically
improve the energy and force errors, but it is required to obtain accurate
Born effective charges.

\begin{table*}[t]
    \centering
    \caption{Test-set performance of the machine-learned force fields for all
    systems considered in this work, including system sizes larger than those
    used for training. All reported errors are RMSEs. None of the training sets
    contained structures as large as the corresponding larger supercells
    reported here. BEC denotes Born effective charge. The column ``LR repr.'' gives the
    representation of the long-range contribution (Sec.~\ref{sec:multipole}):
    learned monopoles $q_i$, learned dipoles $\mathbf{d}_i$, and fixed
    species-dependent monopoles $\bar{q}_s$. For \ce{MAPbI3} and \ce{ZrO2}, all three representations are listed for
    both training modes (Sec.~\ref{sec:zro_bec}).}
    \label{tab:ml_fit}
    \footnotesize
    \setlength{\tabcolsep}{4pt}
    \begin{tabular}{llccccccc}
        \toprule
        \textbf{System} & \textbf{Model} & \textbf{Layer} & \textbf{Targets}
        & \textbf{LR repr.} & \textbf{\#Atoms} & $E$ [meV/atom] & $F$ [meV/\AA] & $\mathrm{BEC}$ [$m|e|$] \\
        \midrule
        \multirow{12}{*}{MAPbI$_3$}
            & SR    & 1 & \(E, F\)                  & -- & 96  & 0.44 & 12.8 & --   \\
            & SR+LR & 1 & \(E, F, \mathrm{BEC}\)    & \(q_i + \bar{q}_s\) & 96  & 0.30 & 11.0 & 38.4 \\
            & SR+LR & 1 & \(E, F, \mathrm{BEC}\)    & \(\mathbf{d}_i + \bar{q}_s\) & 96  & 0.25 &  9.7 & 19.3 \\
            & SR+LR & 1 & \(E, F, \mathrm{BEC}\)    & \(q_i + \mathbf{d}_i + \bar{q}_s\) & 96  & 0.21 &  9.6 & 19.6 \\
            & SR    & 2 & \(E, F\)                  & -- & 96  & 0.09 &  5.9 & --   \\
            & SR+LR & 1 & \(E, F\)                  & \(q_i\) & 96  & 0.20 & 10.6 & 296.3 \\
            & SR+LR & 1 & \(E, F\)                  & \(\mathbf{d}_i\) & 96  & 0.17 &  9.8 & 211.1 \\
            & SR+LR & 1 & \(E, F\)                  & \(q_i + \mathbf{d}_i\) & 96  & 0.16 &  9.7 & 242.9 \\
            & SR    & 1 & \(E, F\)                  & -- & 768 & 0.42 & 38.4 & --   \\
            & SR+LR & 1 & \(E, F, \mathrm{BEC}\)    & \(\mathbf{d}_i + \bar{q}_s\) & 768 & 0.11 & 18.1 & --   \\
            & SR    & 2 & \(E, F\)                  & -- & 768 & 0.13 & 18.1 & --   \\
            & SR+LR & 1 & \(E, F\)                  & \(\mathbf{d}_i\) & 768 & 0.17 & 20.7 & --   \\

        \addlinespace
        \multirow{2}{*}{Solid NaCl}
            & SR    & 1 & \(E, F\)                  & -- & 128 & 0.12 & 7.0 & --  \\
            & SR+LR & 1 & \(E, F, \mathrm{BEC}\)    & \(\mathbf{d}_i + \bar{q}_s\) & 128 & 0.04 & 1.2 & 2.8 \\

        \addlinespace
        \multirow{6}{*}{Liquid NaCl}
            & SR    & 1 & \(E, F\)                  & -- & 128 & 0.87 & 31.7 & --   \\
            & SR+LR & 1 & \(E, F, \mathrm{BEC}\)    & \(\mathbf{d}_i + \bar{q}_s\) & 128 & 0.27 &  6.7 & 12.1 \\
            & SR    & 2 & \(E, F\)                  & -- & 128 & 0.22 &  7.3 & --   \\
            & SR    & 1 & \(E, F\)                  & -- & 256 & 0.93 & 47.0 & --   \\
            & SR+LR & 1 & \(E, F, \mathrm{BEC}\)    & \(\mathbf{d}_i + \bar{q}_s\) & 256 & 0.21 &  8.2 & 13.7 \\
            & SR    & 2 & \(E, F\)                  & -- & 256 & 0.38 & 14.0 & --   \\

        \addlinespace
        \multirow{4}{*}{H$_2$O}
            & SR    & 1 & \(E, F\)                  & -- & 189--192 & 0.16 & 12.2 & --  \\
            & SR+LR & 1 & \(E, F, \mathrm{BEC}\)    & \(\mathbf{d}_i + \bar{q}_s\) & 189--192 & 0.13 &  7.8 & 6.0 \\
            & SR    & 1 & \(E, F\)                  & -- & 384      & 0.10 & 13.6 & --  \\
            & SR+LR & 1 & \(E, F, \mathrm{BEC}\)    & \(\mathbf{d}_i + \bar{q}_s\) & 384      & 0.14 &  7.6 & 6.1 \\

        \addlinespace
        \multirow{7}{*}{ZrO$_2$}
            & SR    & 1 & \(E, F\)                  & -- & 96 & 0.98 & 62.1 & --   \\
            & SR+LR & 1 & \(E, F, \mathrm{BEC}\)    & \(q_i + \bar{q}_s\) & 96 & 0.80 & 52.4 & 73.4 \\
            & SR+LR & 1 & \(E, F, \mathrm{BEC}\)    & \(\mathbf{d}_i + \bar{q}_s\) & 96 & 0.79 & 50.6 & 82.9 \\
            & SR+LR & 1 & \(E, F, \mathrm{BEC}\)    & \(q_i + \mathbf{d}_i + \bar{q}_s\) & 96 & 0.66 & 45.4 & 46.2 \\
            & SR+LR & 1 & \(E, F\)                  & \(q_i\) & 96 & 0.81 & 53.9 & 163.7 \\
            & SR+LR & 1 & \(E, F\)                  & \(\mathbf{d}_i\) & 96 & 0.89 & 52.6 & 1262.7 \\
            & SR+LR & 1 & \(E, F\)                  & \(q_i + \mathbf{d}_i\) & 96 & 0.78 & 48.6 & 703.1 \\
        \bottomrule
    \end{tabular}
\end{table*}

\section{Discussion}
\label{sec:discussion}

The results show that the performance of an explicit long-range model cannot
be judged from \textit{in-domain} test-set errors alone. Within the range of
cell sizes represented during training, an SR model can approximate
correlations arising from long-range electrostatics somehow through an effective
local description. This explains why SR and SR+LR sometimes achieve similar
errors despite their different physical content. The limits of this approximation become apparent when larger
cell sizes and long-wavelength response properties are probed. The
clearest example is \ce{MAPbI3}. SR and SR+LR perform similarly
on the training-domain cells, but differ strongly for the larger
supercells. For liquid \ce{NaCl}, by contrast, the LR contribution already
produces a clear improvement on the smaller cells, and this improvement
becomes larger as the system size increases. Water shows a weaker size dependence. Since water molecules
are overall charge-neutral, their leading intermolecular electrostatic
interaction is dipolar, with an interaction energy that decays as $1/r^3$,
rather than the more slowly decaying ion--ion interaction in \ce{NaCl}.
Therefore these systems differ in how much long-range electrostatics
contributes within the training cells, but they support the same conclusion:
good small-cell accuracy does not guarantee that an SR model remains
accurate when larger length scales become relevant.

An explicit long-range term is not necessarily the only way to reduce errors
for larger cells, but increasing the receptive field of any finite-ranged model does not
by itself guarantee improved size transferability. Additional
message-passing layers extend the receptive field and can
substantially improve accuracy on cells comparable to those used for
training. At the same time, the deeper model may learn correlations that
are specific to the cell sizes and periodic environments represented in
the training data. Consistent with this possibility, the two-layer SR
models considered here achieve low errors on the smaller cells, but their
force errors still increase substantially upon transfer to the larger
cells. Their high in-domain accuracy should therefore not be interpreted
as evidence that they have recovered the asymptotic long-range interaction.

Training SR models directly on larger cells is another way to reduce this
deterioration
by exposing the model to the relevant finite-size environments and energy
and force distributions. We did not investigate this in the present study. Such training would extend the range of cell sizes over which the
model interpolates, but it still cannot impose the correct electrostatic
distance dependence beyond a finite receptive field. Larger-cell
training, increased model depth, and an explicit LR construction should
therefore be distinguished carefully. The first two can improve accuracy
over the range represented by the data and model architecture, whereas the
explicit LR term constrains the behavior beyond that finite range all the way
to infinite range.

The phonon results show why this distinction matters. Increasing the
interaction range improves the phonon dispersion, but the tested two-layer
SR model does not recover the nonanalytic LO--TO splitting. A model with a
fixed finite interaction range can never reproduce the exact
$q\rightarrow0$ limit~\cite{monacelli_marzari}, whereas the explicit long-range term does by construction. The recovery of the LO--TO splitting in \ce{ZrO2},
despite only a moderate reduction in its overall force errors, further shows
that a small change in the total RMSE does not imply that long-range
electrostatics is unimportant for a particular property. The remaining
\ce{ZrO2} errors likely also reflect the complexity of its anharmonic,
multiphase potential-energy surface
~\cite{zro_parlinski1997first,verdi2021thermal,
zro_DENG2023100481}, consistent with the limited improvement in fitting
errors reported for another long-range treatment in Ref.~\cite{Faller2024}.

The comparison of training with and without Born effective charges shows
that direct supervision improves the accuracy of the learned Born effective
charges. For \ce{MAPbI3}, training only on energies and forces yields energy
and force errors comparable to or lower than those of the explicitly
supervised model. The Born effective charge RMSEs of the models trained
without Born effective charges are nevertheless several times larger. As shown for a point-charge model of \ce{NaCl} by
Li and Scandolo~\cite{scandolo_2026}, accurate energies and forces obtained
with charges learned from energies and forces alone do not in general guarantee recovery of the
corresponding LO--TO splitting. In addition, the most suitable
representation differs between the two training modes. With supervision,
the combined monopole and dipole representation gives the most accurate Born
effective charges and the lowest energy and force errors, or is as accurate as
the dipole-only representation, whereas
without supervision, it can give substantially worse Born effective charges
than a simpler representation, although its energy and force errors are as
low or lower. This is consistent with energies and forces in finite training
cells constraining the learned monopoles and dipoles only weakly. Explicit supervision is consequently most
beneficial when quantitatively accurate Born effective charges or
long-wavelength response properties are required, for example for
calculations of phonon, infrared, and other dielectric-response properties
~\cite{schmiedmayer_2024_born,schmiedmayer2026scalar,
falletta2025unified,Gigli2022}.

The choice of training information involves both computational cost and
physical scope. In the calculations performed here, obtaining Born effective charges
with DFPT in VASP is approximately three times more expensive than a
ground-state energy and force calculation, and such labels are generally
absent from existing MLIP datasets. Generating first-principles data for
substantially larger cells would likewise be costly. The two types of data
are not interchangeable. Larger-cell calculations provide energies and
forces under different finite-size conditions, whereas the Born effective
charge tensors, together with the dielectric screening entering the
long-range expression, directly constrain the long-wavelength $q\rightarrow0$ dipolar
response, which is never actually present in large supercells. The explicit LR decomposition introduces the appropriate
asymptotic form and improves transferability across system sizes, even when
its effect on in-domain fitting errors is modest.

\section{Conclusion}
\label{sec:Conclusion}

We have introduced an explicit long-range electrostatic contribution into
the GRACE machine-learning architecture. The model represents the polarization by learned atomic monopoles and dipoles, whose derivatives give Born effective charges that can be used as training targets. The same learned
atomic monopoles and dipoles enter a reciprocal-space Ewald summation for the
long-range energy, thereby combining a flexible short-range potential with
an explicit description of the long-range electrostatic interaction.

The central result of this work is that in-domain test-set accuracy alone
is not sufficient to establish whether a machine-learned potential has
recovered the correct long-range physics. A finite-range model can
approximate electrostatic correlations within the cell sizes represented
during training and may consequently achieve energy and force errors
similar to those of an explicit long-range model. Differences become more
apparent when the models are probed at larger length scales. The SR+LR
models generally show a smaller deterioration in force accuracy upon
transfer to larger cells, and the phonon calculations recover the
characteristic LO--TO splitting near the Brillouin-zone center. Increasing
the number of layers of the SR model improves its accuracy over a larger but still
finite receptive field, but does not reproduce this nonanalytic
long-wavelength behavior. Size transferability and phonon properties at $q \to 0$ therefore provide essential tests of long-range models beyond
conventional in-domain error metrics.

The results also distinguish the role of the LR decomposition from that of
explicit Born effective charge supervision. Introducing the LR term
lowers the force errors compared with the equivalent one-layer SR model at
all investigated training-set sizes. Trained only on energies and forces,
this formulation can already provide an accurate potential. Direct
supervision does not systematically improve the energy and force errors.
For \ce{ZrO2} and \ce{MAPbI3}, which both have strongly anisotropic and
environment-dependent Born effective charge tensors, direct supervision reduces the Born
effective charge errors several times compared with the model trained
without them. For these two systems, combining learned monopoles and
dipoles reduces or maintains the energy and force errors compared with either
alone. With supervision, this also holds for the Born effective charges.
Without supervision, the combined representation does not necessarily yield
more accurate Born effective charges. Since energies and forces alone do not
reliably determine the long-wavelength limit, direct Born effective charge
supervision is most valuable when accurate long-wavelength response
properties or physically interpretable Born effective charges are required,
rather than being a prerequisite for every application of the LR model.

While this manuscript was in preparation, Li and Scandolo introduced a
closely related approach in which Born effective charges are obtained from
dipole derivatives and used to construct an Ewald long-range
energy~\cite{scandolo_2026}. Together, these studies highlight the
importance of incorporating the appropriate asymptotic electrostatic
response into machine-learned potentials for polar systems and establish
long-wavelength lattice dynamics as a sensitive benchmark for such models.

\section{Computational Details}
\label{sec:Computational}

\subsection{General Machine-Learning Protocol}
\label{sec:cd_ml_protocol}

All machine-learning calculations in this work were performed with
version 0.5.7 of the GRACEMaker package. All models were trained with the Adam
optimizer~\cite{kingma2014adam} and a cosine-decay learning-rate schedule~\cite{loshchilov2016sgdr} for a fixed number of
epochs, after which the validation errors had leveled off.

For each system, we trained five independently initialized
machine-learned force fields, each on a different random division of the
data into training, validation, and test sets in a ratio of 80/10/10.
Unless stated otherwise, model performance is reported as the RMSE in
energies, forces, and Born effective charges on the held-out test set,
averaged over the five models. The models trained on energies and forces
only use the same settings as the corresponding supervised models, but with
zero weight on the Born effective charge loss and without the fixed monopoles
$\bar{q}_s$.

The
values of $\bar{\varepsilon}_{\infty}$ used for each system are listed in
Table~\ref{tab:dielectric}.

Throughout this section, the architecture of each single-layer GRACE model
is reported using the shorthand notation summarized in Table~\ref{tab:grace_notation}.
\begin{table}[htbp]
    \centering
    \small
    \caption{Notation used for the GRACE and Ewald parameters reported
    throughout this section.}
    \label{tab:grace_notation}
    \begin{tabular}{ll}
        \toprule
        Symbol & Meaning \\
        \midrule
        $r_c$ & Cutoff radius \\
        $l_{\max}$ & Maximum angular momentum of the product basis \\
        $n_{\mathrm{rad}}^{\mathrm{base}}$ & Number of primitive radial basis functions \\
        $n_{\mathrm{rad}}^{\mathrm{max}}$ & Maximum number of radial output functions \\
        $\nu_{\max}$ & Maximum many-body correlation order \\
        $n_{\mathrm{emb}}$ & Chemical embedding dimension \\
        $n_{\mathrm{dens}}$ & Nonlinear energy readout channels \\
        \midrule
        $k_{\max}$ & Reciprocal-space Ewald cutoff \\
        $\sigma$ & Gaussian smearing width \\
        \bottomrule
    \end{tabular}
\end{table}
The long-range energy of Eq.~\eqref{eq:ewald_energy} was evaluated using
reciprocal-lattice vectors
$\mathbf{G}_{hkl}=h\mathbf{b}_1+k\mathbf{b}_2+l\mathbf{b}_3$, with integer
indices $h$, $k$, and $l$ ranging from $-k_{\max}$ to $k_{\max}$.
The $\mathbf{G}=0$ contribution was excluded. Unless stated otherwise, a
Gaussian smearing width of $\sigma=\SI{1.5}{\angstrom}$ was used.
\begin{table}[htbp]
    \centering
    \caption{Mean electronic (clamped-ion) dielectric constant
    $\bar{\varepsilon}_{\infty}$ used for each system.}
    \label{tab:dielectric}
    \begin{tabular}{lc}
        \toprule
        \textbf{System} & $\bar{\varepsilon}_{\infty}$ \\
        \midrule
        Solid \ce{NaCl}  & 2.415 \\
        Liquid \ce{NaCl} & 1.938 \\
        \ce{MAPbI3}      & 5.395 \\
        \ce{ZrO2}        & 5.572 \\
        \ce{H2O}         & 1.729 \\
        \bottomrule
    \end{tabular}
\end{table}
\subsection{General Phonon Methodology}
\label{sec:cd_phonon}

Phonon band structures were calculated using the finite-displacement method
as implemented in \textsc{Phonopy}~\cite{TOGO20151,TOGO_2023}. For the SR
models, forces for the displaced structures were evaluated through the
VASP--GRACE interface~\cite{vasp_grace_wiki}. For the SR+LR models, forces
were evaluated directly with the GRACE models using the TensorPotential
ASE-compatible calculator \texttt{TPCalculator}
~\cite{PhysRevX.14.021036,Larsen2017ASE}. In both cases, the resulting
forces were processed with \textsc{Phonopy} to obtain the phonon
dispersions.

\subsection{Solid NaCl}
\label{sec:cd_nacl_solid}

For solid \ce{NaCl}, we use the dataset generated in
Ref.~\cite{Faller2024}. The structures were obtained from a molecular
dynamics simulation of a 128-atom fcc supercell heated from 200 to
900~K over 100\,000 steps in the NPT ensemble. This temperature range
lies below the experimental melting point of NaCl
(1074~K at ambient pressure~\cite{chase1998janaf}) and was used to sample
the solid phase.

Energies, forces, Born effective charges, and dielectric tensors were
computed with \textsc{VASP}
~\cite{kresse1993ab,kresse1994norm,kresse1996efficiency,
kresse1996efficient,kresse1999ultrasoft}. Born effective charges and
electronic dielectric tensors were obtained using density-functional
perturbation theory (DFPT)
~\cite{dfpt_hamann,dfpt_herz,dfpt_kresse}. The calculations employed the
PBE exchange--correlation functional~\cite{perdew1996}, a plane-wave
energy cutoff of \SI{400}{eV}, Gaussian smearing with a width of
\SI{0.05}{eV}, reciprocal-space projection, and an electronic energy
convergence criterion of \SI{1e-8}{eV}. The Brillouin zone was sampled at
the $\Gamma$ point. The projector-augmented-wave potentials~\cite{bloechl1994projector}
\texttt{Na\_pv} (PBE, 19Sep2006) and \texttt{Cl} (PBE, 06Sep2000) were
used for Na and Cl, respectively.

The phonon calculations discussed in Sec.~\ref{sec:loto_nacl} were
performed using a $12\times12\times12$ supercell constructed from the
two-atom primitive cell, corresponding to 3456 atoms, following the
general finite-displacement procedure described in
Sec.~\ref{sec:cd_phonon}.

For the single-layer GRACE models, we used a cutoff radius
$r_c=\SI{6}{\angstrom}$, $l_{\max}=4$,
$n_{\mathrm{rad}}^{\mathrm{base}}=6$,
$n_{\mathrm{rad}}^{\mathrm{max}}=32$, $\nu_{\max}=4$,
$n_{\mathrm{emb}}=32$, and $n_{\mathrm{dens}}=12$.
The long-range Ewald contribution was evaluated during training with
$k_{\max}=12$ and $\sigma=\SI{1.5}{\angstrom}$.

\subsection{Liquid NaCl}
\label{sec:cd_nacl_liquid}

For liquid \ce{NaCl}, we used the dataset of Ref.~\cite{Faller2024}
consisting of 1014 structures containing 64 Na and 64 Cl atoms. The
configurations were sampled from \textsc{VASP} molecular dynamics
simulations of 50\,000 steps with a time step of 1.5~fs, during which the
system was heated from 1100 to 1400~K using a Langevin thermostat.

To test transferability to larger system sizes, we additionally generated
256-atom configurations containing 128 Na and 128 Cl atoms. A preliminary
machine-learned force field~\cite{jinnouchi2019fly}, trained on the
128-atom dataset of Ref.~\cite{Faller2024}, was used to perform molecular
dynamics for the larger cell. The simulation was run for 200\,000 steps
with a time step of 1~fs at 1250~K using a Langevin thermostat, from which
200 configurations were sampled for testing.

Energies, forces, Born effective charges, and dielectric tensors were
computed with \textsc{VASP}, following the DFPT procedure described in
Sec.~\ref{sec:cd_nacl_solid}. The calculations used a plane-wave cutoff of
\SI{400}{eV}, Gaussian smearing with a width of \SI{0.05}{eV}, automatic
real-space projection, and an electronic energy convergence criterion of
\SI{1e-7}{eV}. The PAW potentials \texttt{Na\_pv} (PBE, 19Sep2006) and
\texttt{Cl} (PBE, 06Sep2000) were used for Na and Cl, respectively. A
degeneracy threshold of \SI{1e-6}{eV} was used for identifying degenerate
bands.

For the 256-atom cells, the Brillouin zone was sampled at the
$\Gamma$ point. For the 128-atom cells, a two-$k$-point mesh generated from
bcc reciprocal basis vectors with zero shift was used to maintain a
comparable $k$-point sampling density.

For the single-layer GRACE models, we used
$r_c=\SI{6}{\angstrom}$, $l_{\max}=4$,
$n_{\mathrm{rad}}^{\mathrm{base}}=6$,
$n_{\mathrm{rad}}^{\mathrm{max}}=32$, $\nu_{\max}=4$,
$n_{\mathrm{emb}}=32$, and $n_{\mathrm{dens}}=12$.
The long-range Ewald contribution was evaluated with
$k_{\max}=12$ and $\sigma=\SI{1.5}{\angstrom}$.

In addition to the single-layer SR and SR+LR models, we trained a
two-layer GRACE model without the explicit long-range contribution for the
comparison in Sec.~\ref{sec:size_nacl_liquid}. All remaining model
parameters were kept identical to those of the single-layer architecture.
\subsection{\ce{ZrO2}}
\label{sec:cd_zro2}

The \ce{ZrO2} dataset consists of 592 structures, each containing 32 Zr and
64 O atoms and spanning the cubic, tetragonal, and monoclinic phases. Further
details on the dataset are given in Ref.~\cite{verdi2021thermal}.

Energies, forces, Born effective charges, and dielectric tensors were
computed with \textsc{VASP}, following the DFPT procedure described in
Sec.~\ref{sec:cd_nacl_solid}. The calculations employed the PBEsol
exchange--correlation functional~\cite{perdew2008}, a plane-wave energy
cutoff of \SI{450}{eV}, Gaussian smearing with a width of \SI{0.05}{eV},
automatic real-space projection, and an electronic energy convergence
criterion of \SI{1e-6}{eV}. The PAW potentials \texttt{Zr\_sv}
(PBE, 04Jan2005) and \texttt{O\_s} (PBE, 07Sep2000) were used for Zr and O,
respectively. The Brillouin zone was sampled using a
$2\times2\times2$ $k$-point mesh.

Unlike the other systems considered in this work, for \ce{ZrO2} we used
the combined monopole and dipole representation of Eq.~\eqref{eq:combined},
including the learned monopole $q_i$ in addition to the fixed
species-dependent shift $\bar{q}_s$. We found that this additional learned
degree of freedom improves the description of the Born effective charges
for zirconia, whereas the dipole representation with the fixed
species-dependent shift was sufficient for the other systems.

The phonon band structures discussed in Sec.~\ref{sec:loto_zro2} were
computed following the general procedure described in
Sec.~\ref{sec:cd_phonon}. The calculations employed $8\times8\times8$ supercells constructed from the
12-atom unit cells of all three polymorphs, corresponding to 6144 atoms.

For the single-layer GRACE models, we used
$r_c=\SI{6}{\angstrom}$, $l_{\max}=4$,
$n_{\mathrm{rad}}^{\mathrm{base}}=8$,
$n_{\mathrm{rad}}^{\mathrm{max}}=32$, $\nu_{\max}=4$,
$n_{\mathrm{emb}}=32$, and $n_{\mathrm{dens}}=16$.
The long-range Ewald contribution was evaluated during training with
$k_{\max}=14$ and $\sigma=\SI{1.0}{\angstrom}$.
\subsection{\ce{H2O}}
\label{sec:cd_H2O}

We used the dataset of Ref.~\cite{Hilpert}, containing 2370 structures with
63 or 64 \ce{H2O} molecules and 251 structures with 128 \ce{H2O} molecules. Only
the 63- and 64-molecule configurations were used for training, while the
128-molecule supercells were reserved for the size-transferability tests
discussed in Sec.~\ref{sec:size_H2O}.

Energies, forces, Born effective charges, and dielectric tensors were
computed with \textsc{VASP}, following the DFPT procedure described in
Sec.~\ref{sec:cd_nacl_solid}. The calculations employed the revised
Perdew--Burke--Ernzerhof (RPBE) exchange--correlation functional
~\cite{hammer1999} together with the Grimme DFT-D3 dispersion correction
~\cite{grimme2010}, a plane-wave energy cutoff of \SI{2000}{eV}, Gaussian
smearing with a width of \SI{0.10}{eV}, automatic real-space projection,
and an electronic energy convergence criterion of \SI{1e-6}{eV}. The PAW
potentials \texttt{H\_h} (PBE, 06Feb2004) and \texttt{O\_h}
(PBE, 19Jan2021) were used for H and O, respectively. Following
Ref.~\cite{Hilpert}, we employ these hard PAW potentials together with the
high plane-wave cutoff to minimize plane-wave basis-set errors. Previous
convergence tests for this water dataset showed that substantially lower
cutoffs can give rise to appreciable Pulay-stress errors and corresponding
errors in the equilibrium volume.

For the 128-molecule supercells, the Brillouin zone was sampled at the
$\Gamma$ point. For the 63- and 64-molecule cells, a two-$k$-point mesh
generated from bcc reciprocal basis vectors was used to maintain a
comparable $k$-point sampling density.

For the single-layer GRACE models, we used
$r_c=\SI{6}{\angstrom}$, $l_{\max}=4$,
$n_{\mathrm{rad}}^{\mathrm{base}}=6$,
$n_{\mathrm{rad}}^{\mathrm{max}}=32$, $\nu_{\max}=4$,
$n_{\mathrm{emb}}=64$, and $n_{\mathrm{dens}}=12$.
The long-range Ewald contribution was evaluated during training with
$k_{\max}=12$ and $\sigma=\SI{1.5}{\angstrom}$.
\subsection{\ce{MAPbI3}}
\label{sec:cd_mapbi3}

The \ce{MAPbI3} dataset was generated from the structures of
Ref.~\cite{schmiedmayer_efg} and contains 96-atom and 768-atom
supercells. For the 96-atom cells, energies, forces, Born effective
charges, and dielectric tensors were computed and used for training. The larger 768-atom $4\times4\times4$ supercells were used
only for the size-transferability tests discussed in
Sec.~\ref{sec:size_mapbi3}. For these structures, only energies and forces
were evaluated because of the substantially higher computational cost of
the corresponding DFPT calculations.

The reference calculations were performed with \textsc{VASP}, following
the DFPT procedure described in Sec.~\ref{sec:cd_nacl_solid}. We used the
PBE exchange--correlation functional~\cite{perdew1996}, a plane-wave
energy cutoff of \SI{800}{eV}, Gaussian smearing with a width of
\SI{0.05}{eV}, automatic real-space projection, and an electronic energy
convergence criterion of \SI{1e-6}{eV}. The PAW potentials \texttt{Pb}
(PBE, 08Apr2002), \texttt{I} (PBE, 08Apr2002), \texttt{C\_h}
(PBE, 20Jan2021), \texttt{N\_h} (PBE, 19Jan2021), and \texttt{H\_h}
(PBE, 06Feb2004) were used for Pb, I, C, N, and H, respectively.

For the 96-atom supercells, the Brillouin zone was sampled using a
$4\times4\times4$ Monkhorst--Pack mesh~\cite{monkhorst1976special}. This sampling
is denser than the one used in Ref.~\cite{schmiedmayer_efg}, motivated by
inconsistencies observed in the Born effective charge magnitudes across
different supercell sizes at a coarser sampling density. For
the 768-atom supercells, energies and forces were evaluated using a
$2\times2\times2$ Monkhorst--Pack mesh.

For the single-layer GRACE models, we used
$r_c=\SI{6}{\angstrom}$, $l_{\max}=4$,
$n_{\mathrm{rad}}^{\mathrm{base}}=8$,
$n_{\mathrm{rad}}^{\mathrm{max}}=64$, $\nu_{\max}=4$,
$n_{\mathrm{emb}}=64$, and $n_{\mathrm{dens}}=16$.
The long-range Ewald contribution was evaluated during training with
$k_{\max}=12$ and $\sigma=\SI{1.5}{\angstrom}$.
\section{Author Declarations}
The authors have no conflicts to disclose.
\section{Acknowledgements}
\label{sec:Acknowledgements}
This research was funded in whole by the Austrian Science Fund (FWF) 10.55776/COE5 and 10.55776/F8100. For open access purposes, the author has applied a CC BY public copyright license to any author accepted manuscript version arising from this submission. The computational results presented have been achieved in part using Austrian Scientific Computing (ASC) resources.
A.R. acknowledges useful discussions with Michael Sahre and Ferenc Karsai, and thanks Michael Sahre and Georg Gentner for proofreading the manuscript.
\section{Data Availability}
The data that support the findings of this study will be made openly available upon publication.
\newpage
\section{Bibliography}
\bibliography{ref.bib}
\end{document}